# Room temperature exciton polaritons in monolayer $WS_2$ with suspended $SiN_x$ photonic crystal[*]

HUA Yu[1, 2], ZHOU Jiaru[1, 2], LI Hao[1], LI Geng[1, 2, 3], FAN Xiaofeng[4], GU Changzhi[1, 2, 3], LIU Baoli[1, 2, 3, *]

1. Nanoscale Physics and Devices Laboratory, Institute of Physics, Chinses Academy of Sciences, Beijing 100190, China
2. School of Physical Sciences, University of Chinese Academy of Sciences, Beijing 100049, China
3. Key Laboratory of Vaccum Physics, University of Chinese Academy of Sciences, Beijing 100049, China
4. School of Materials Science and Engineering, Jilin University, Changchun, 130022, China

## Abstract

Exciton polaritons arising from strong exciton-photon coupling hold great promise for developing novel polaritonic devices and studying quantum many-body physics. However, due to the relatively small exciton binding energy of most semiconductor materials, exciton polaritons can typically only be realized at low temperatures (~4 K), which limits their room-temperature applications. Therefore, there is an urgent need to develop a platform capable of generating exciton polaritons at room temperature to facilitate both fundamental research and practical applications.

In this work, leveraging the room-temperature stability of excitons in monolayer $WS_2$ and the ultrahigh quality factor of bound states in the continuum (BICs) in photonic crystals, we successfully designed and fabricated a composite device consisting of a substrate-free $SiN_x$ one-dimensional grating and a monolayer $WS_2$, demonstrating room-temperature generation of exciton polaritons. Through measuring the momentum-resolved photoluminescence spectrum of the device, we obtained the exciton-polariton dispersion curve with the clear mode anticrossing characteristics. This unambiguously confirms the formation of distinct upper and lower polariton branches, evidencing strong coupling between monolayer $WS_2$ excitons and cavity photons. By applying a coupled-oscillator model to the experimental dispersion, we extracted an exciton-photon coupling strength of ~17.8 meV and a Rabi splitting as high as ~34.6 meV, which rigorously satisfy the strong coupling criteria.

In conclusion, we successfully achieved room-temperature strong coupling between $WS_2$ excitons and cavity photons by harnessing the ultrahigh quality factor of bound states in the continuum within a suspended microcavity. This novel suspended microcavity design with an ultrahigh quality factor effectively eliminates substrate-induced energy dissipation, thereby fully preserving the intrinsically large oscillator strength of the excitons. Ultimately, this heterostructure provides a robust foundation for integrating van der Waals materials into room-temperature quantum and polaritonic devices, and paves the way for room-temperature observation of macroscopic quantum phenomena such as polariton Bose-Einstein condensation as well as the development of ultra-low-threshold coherent light sources.

**Keywords：** exciton-polariton; transitional metal disulfides; photonic crystal; light-matter interaction

**DOI：**

CSTR: 32037.14.aps.75.20260478

**Funds:** Project supported by the National Key Research and Development Program of China (Grant Nos. 2024YFA1207700, 2021YFA1400700, 2022YFA1204100), the National Natural Science Foundation for Young Scientists of China (Grant No. 12404042), and the China Postdoctoral Science Foundation (Grant No. GZC20241892).

**Corresponding author:**

LIU Baoli: E-mail: blliu@iphy.ac.cn.

# 1 Introduction

Exciton-polaritons are quasiparticles formed by the strong coupling between excitons and photons. They have attracted intense attention as core components of modern photonic technologies[1-4]. Exciton-polaritons exhibit spontaneously generated coherence and extremely low effective mass. These properties provide a significant physical basis for observing Bose-Einstein condensates[5,6], superfluidity[7], and other quantum many-body physical phenomena.

Exciton-polaritons arise from the strong coupling between excitons and photons in optical microcavities, representing a quantum superposition of excitonic and photonic states. In this process, optical microcavities facilitate Rabi oscillation between photons and two-level or multi-level systems, promoting rapid mutual conversion[8]. Consequently, the strong optical-field confinement capability of optical microcavities plays a crucial role in this conversion process, driving the development of optical microcavity structure designs.

Optical microcavities are miniature resonators with dimensions comparable to the photon wavelength. They include Fabry-Perot (FP) cavities, whispering gallery mode (WGM) cavities, and photonic crystal (PC) cavities. These structures are widely used in photonic chips, sensing, quantum information, and other fields[9-12]. In exciton-polariton systems, FP cavities are the most commonly used microcavities. They typically consist of distributed Bragg reflectors, which are formed by periodically stacking dielectric layers with different refractive indices at subwavelength scales.

Furthermore, strict lattice constant matching conditions must be satisfied between the material layers and the luminescent medium[13-15]. WGM cavities utilize total internal reflection (TIR) to confine light within a ring cavity, forming resonant modes. They exhibit relatively high quality factors and small mode volumes[16]. PC cavities are optical structures formed by the periodic arrangement of dielectrics with different refractive indices. Compared with traditional optical resonators, they possess ultra-high quality factors, extremely small mode volumes, and high integrability[17,18]. By optimizing the periodic structure through band engineering, the dispersion relation of photonic crystals can be freely tuned. This offers unique advantages and significant application potential in the research of exciton-polariton devices[19-21].

To date, research on exciton-polariton physics and devices has largely relied on III-V (GaAs) and II-VI (CdTe) quantum well materials[22-24]. Although microcavity fabrication techniques for these materials are quite mature, their exciton binding energies are lower than the thermal activation energy at room temperature. Consequently, they typically operate only at low temperatures (~4 K), which limits the widespread application of exciton-polaritons. Selecting material systems with high exciton binding energies and high oscillator strengths offers the potential to achieve strong coupling at room temperature. This would form exciton-polaritons and lay a solid physical foundation for realizing exciton-polariton devices.

In recent years, researchers have investigated various materials with high exciton binding energies to achieve exciton-polaritons at room temperature[25]. Examples include GaN, ZnO[14,26], organic semiconductors[27], perovskite semiconductors[28], and two-dimensional materials[29]. Among these, direct-bandgap monolayer two-dimensional transition-metal dichalcogenides (TMDCs)[30] exhibit exciton binding energies exceeding ~150 meV[31-33] and high oscillator strengths[34]. These properties demonstrate significant advantages in the research of room-temperature exciton-polariton devices. Although recent studies on TMDC-based exciton-polaritons have attracted considerable interest, enhancing the optical microcavity $Q$ factor remains a key challenge. Improving the $Q$ factor strengthens light confinement and extends photon lifetime, thereby enhancing the strong coupling between monolayer TMDC excitons and cavity photons. Therefore, designing optical microcavity structures with simple configurations and strong field localization capabilities has become a research focus in this field.

# 2 Experimental System and Measurement Methods

We constructed a polarization-and momentum-resolved spectroscopy system. This system acquires spectral information in momentum space in a single acquisition, significantly improving measurement efficiency compared with traditional multi-angle measurements. Additionally, the system features independently tunable excitation and detection polarizations. It allows the selection of different excitation sources, such as continuous-wave lasers, halogen lamps, and supercontinuum lasers, as needed[35].

This work primarily utilizes the momentum-resolved spectroscopy mode of the system.

In this mode, an imaging spectrometer detects momentum space information, with the entrance slit conjugate to the back focal plane image of the secondary imaging. Light entering the spectrometer is separated by an internal diffraction grating and finally collected by a two-dimensional array charge-coupled detector (CCD) (Symphony II 1024×256 BIDD). One axis of the CCD (pixel columns) is parallel to the entrance slit and resolves the in-plane momentum $\boldsymbol{k}_{\parallel}$ of the light. The other axis (pixel rows) resolves the wavelength of the light. Using the imaging measurement mode of the CCD, dispersion spectra along the direction of the entrance slit in momentum space can be obtained in a single measurement.

In the momentum-resolved photoluminescence measurements, a continuous-wave solid-state laser (532 nm) was used to excite the monolayer $WS_2/SiN_x$ photonic crystal sample. The laser power was 25 μW, and the spot size was approximately 2 μm. The acquisition parameters were as follows: grating density of 300 gr/mm, slit width of 100 μm, integration time of 10 s, and sample temperature at room temperature (~300 K). The collected signal was first processed for polarization resolution using a linear polarizer. It was then detected by a Jobin-Yvon iHR 550 spectrometer equipped with a liquid nitrogen-cooled CCD. During the testing process, the sample was placed on a high-precision rotation stage to precisely adjust the detection direction.

# 3 Experimental Results and Discussion

This paper presents a one-dimensional optical microcavity with subwavelength thickness based on a suspended $SiN_x$ photonic crystal structure. We combined this structure with monolayer $WS_2$ to fabricate an exciton-polariton composite device, thereby achieving strong exciton-photon coupling at room temperature. In an optical microcavity, the quality factor is defined as the ratio of stored energy to dissipated energy within a periodic structure[36]. Without considering material optical absorption, the magnitude of the quality factor depends on the radiation loss at the cavity boundaries[37]. A high quality factor reflects the light field confinement capability. It can effectively extend the cavity photon lifetime, thereby achieving strong coupling between excitons and cavity photons[38]. Therefore, designing optical microcavities with high quality factors is crucial for exciton-polariton research[25]. Slab PC structures have attracted widespread attention due to their ultra-small mode volumes and extremely high quality factors. These structures achieve three-dimensional strong confinement of the light field using in-plane photonic bandgaps and out-of-plane TIR[37]. However, most PC cavities are designed to be directly attached to substrates. This leads to increased vertical loss in the substrate direction, enhancing the coupling between resonant modes and radiation modes, and ultimately reducing the quality factor of the optical microcavity[39].

We designed and fabricated a substrate-free one-dimensional grating photonic crystal structure using $SiN_x$ thin films (refractive index $n = 2.20$ in the visible range). Due to the in-plane anisotropy of the grating structure, the optical response of this structure is highly sensitive to the polarization direction of the incident light, as shown in Figure 1(a). The direction perpendicular to the grating stripes is defined as the $x$-axis, the direction along the grating stripes is defined as the $y$-axis, and the direction perpendicular to the grating plane is defined as the $z$-axis. Polarization directions parallel and perpendicular to the grating stripes correspond to transverse electric (TE) and transverse magnetic (TM) modes, respectively. The $z$-axis direction features an air-$SiN_x$-air symmetric configuration. This allows the photonic crystal to achieve strong light field localization in the vertical direction. Furthermore, the optical eigenmodes within the photonic crystal can be more strictly decoupled into TE and TM modes, providing a basis for precise tuning of optical bands. The main parameters of the grating include the grating period $\Lambda$, groove width $w$, and thickness $t$. By adjusting $\Lambda$ and $w$, the resonance wavelength of the $SiN_x$ photonic crystal can be freely tuned[35]. In this work, we used electron beam lithography (EBL) technology to fabricate suspended grating structures with overall dimensions of 20 μm×100 μm on $SiN_x$ thin films, using optimized structural parameters ($\Lambda = 400$ nm, $w = 145$ nm, $t = 100$ nm).

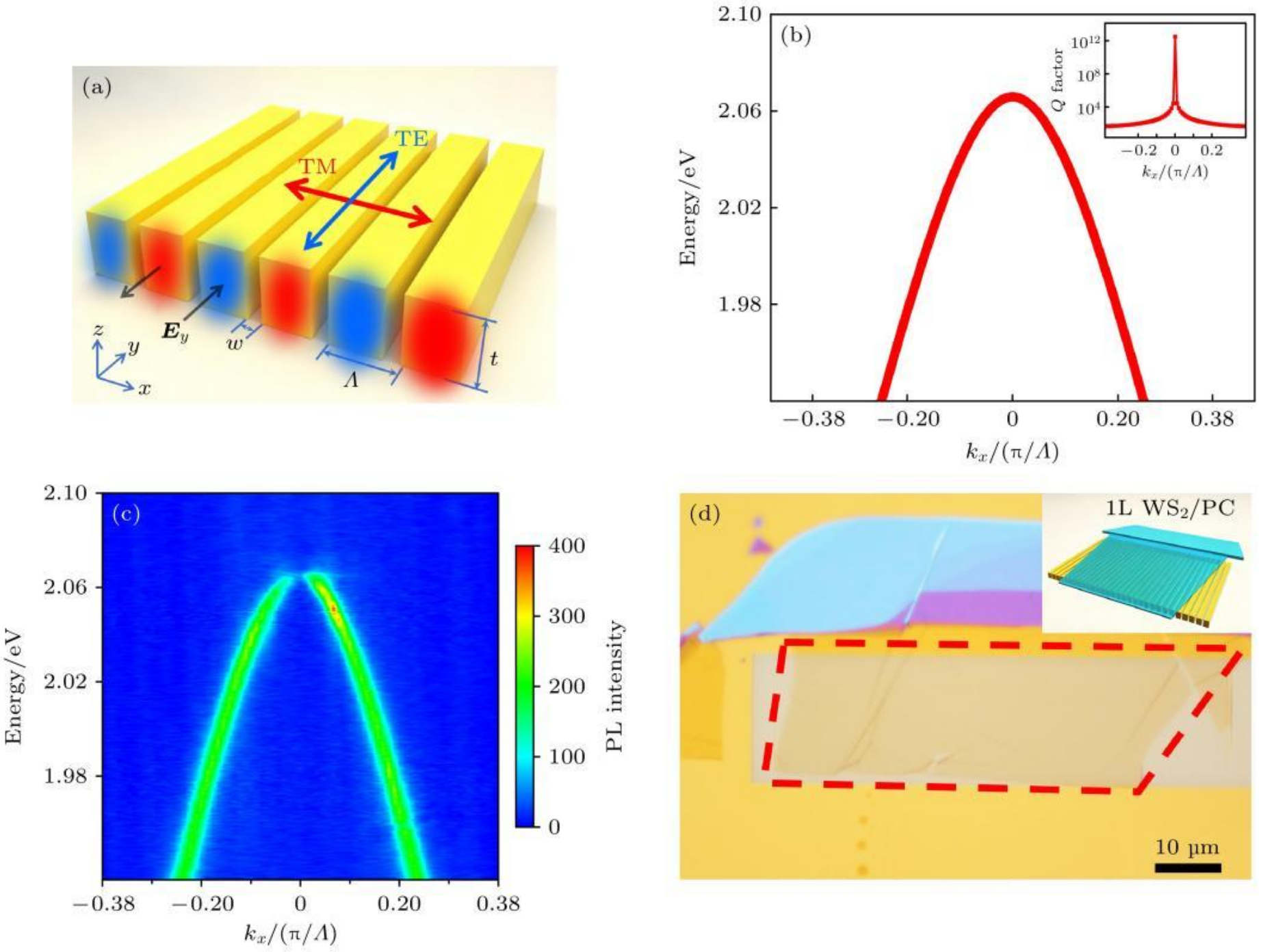

**Fig. 1 (a) Illustration of the $SiN_x$ grating and the simulated electric field distribution for the TE mode. The directions of the electric field $E_y$ along the $y$ and -$y$ axes are represented by red and blue colors, respectively; (b) Simulation results of the photonic dispersion and quality factor (inset) of the $SiN_x$ grating; (c) Experimentally measured photonic dispersion of the $SiN_x$ grating; (d) Optical image of a 1L $WS_2$ flake transferred onto $SiN_x$ gratings under a 100× objective, with the schematic diagram of the 1L $WS_2$/$SiN_x$ PC device shown in the inset.**

The grating structure supports bound states in the continuum (BIC) with infinite quality factors. We calculated the photonic dispersion relations and quality factors of the $SiN_x$ photonic crystal, as shown in Fig. 1(b). The transverse electric (TE) mode at the $\Gamma$ point ($k_x = 0$) corresponds to the BIC state, exhibiting a quality factor exceeding $10^{12}$. This suspended structure achieves strong vertical confinement of the optical field by leveraging the refractive index contrast between the $SiN_x$ layer and the surrounding air layers. The measured photonic dispersion of the fabricated structure, presented in Fig.

1(c), is in good agreement with the simulated results. The dark spot at the $\Gamma$ point in spectra provides direct evidence of the BIC state within the grating[35].

Selecting a gain medium with stable excitons at room temperature is crucial for realizing room-temperature exciton polaritons. We employed $WS_2$ as the gain medium because it possesses an exceptionally high exciton binding energy (~430 meV) at 300 K, which far exceeds the thermal activation energy at room temperature (~25.85 meV)[19,33]. We isolated monolayer $WS_2$ from bulk material using mechanical exfoliation[40] and transferred it onto the polycarbonate (PC) surface via dry transfer techniques. To facilitate the formation of exciton polaritons, the monolayer $WS_2$ serving as the gain medium must be sufficiently large and flat to cover the entire $SiN_x$ grating, as illustrated in Fig. 1(d).

We performed momentum-resolved photoluminescence (PL) spectroscopy on the monolayer $WS_2/SiN_x$ photonic crystal hybrid device, specifically measuring the hybrid structure, the bare grating, and the monolayer $WS_2$ transferred onto the grating. Figure 2(a) displays the angle-resolved spectrum of the monolayer $WS_2/SiN_x$ PC hybrid device. Unlike the dispersionless spectrum associated with exciton emission, the momentum-resolved spectrum of the hybrid device exhibits distinct anticrossing characteristics. This observation indicates strong coupling between the monolayer $WS_2$ excitons and cavity photons. The resulting momentum-dependent spectrum originates from exciton-polariton emission, which splits into the lower polariton branch (LPB) and the upper polariton branch (UPB).

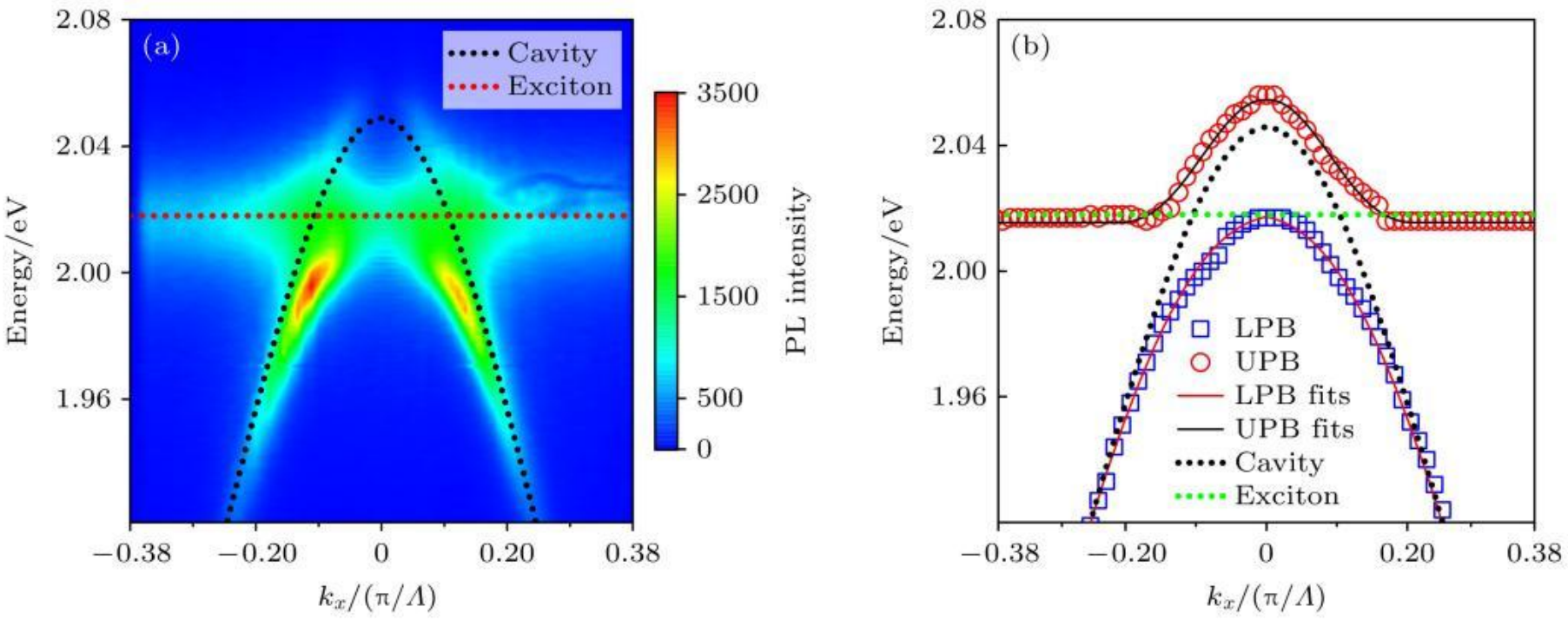

**Fig. 2 (a) Momentum-resolved photoluminescence (PL) spectrum of the 1L $WS_2$-PC integrated device, showing identical anti-crossing polariton modes; (b) experimental (derived from panel (a)) and fitted results for the upper and lower branch dispersions of exciton-polaritons.**

The Rabi splitting value $2\hbar\Omega$ and the coupling strength $g$ are key parameters characterizing the exciton–photon coupling strength. We fitted the photon dispersion of the coupled modes in the monolayer $WS_2/SiN_x$ PC. The energies of the upper and lower exciton polariton branches, $E_{LPB}$ and $E_{UPB}$, along with the corresponding Rabi splitting value $2\hbar\Omega$, are given by the following equation[41]:

$$
\begin{aligned}
E_{LPB,UPB}(k_x) = {} & \frac{1}{2}\left[E_{exc} + E_{cav}(k_x) + i\frac{\gamma_{cav}+\gamma_{exc}}{4}\right] \\
& \pm \sqrt{g^2 + \frac{1}{4}\left[E_{exc} - E_{cav}(k_x) + i\frac{\gamma_{cav}+\gamma_{exc}}{2}\right]^2},
\end{aligned}
\tag{1}
$$

$$2\hbar\Omega = \sqrt{4g^2 - (\gamma_{\text{cav}} - \gamma_{\text{exc}})^2/4} \tag{2}$$

Here, $E_{\text{exc}}$ denotes the exciton energy, $\gamma_{\text{exc}}$ and $\gamma_{\text{cav}}$ represent the full width at half maximum of the uncoupled exciton and cavity photon radiation modes, respectively, and $g$ indicates the exciton-photon coupling strength. To satisfy the criterion for strong exciton-photon coupling, the Rabi splitting and exciton-photon coupling strength must adhere to the following conditions:

$$2\hbar\Omega > \frac{\gamma_{\text{cav}}+\gamma_{\text{exc}}}{2} \tag{3}$$

$$2g > \sqrt{\frac{(\gamma_{\text{exc}}^2+\gamma_{\text{cav}}^2)}{2}} \tag{4}$$

To calculate the Rabi splitting value and the exciton-photon coupling strength of the hybrid device, we normalized the angle-resolved PL spectra of the bare grating, the monolayer $WS_2$ transferred outside the grating structure, and the monolayer $WS_2/SiN_x$ photonic crystal hybrid structure, as shown in Figure 3. First, we extracted the full width at half maximum (FWHM) of the cavity photon and exciton radiation modes from the spectra in Figures 3(a) and 3(b). The values are $\gamma_{\text{cav}} \approx 20.3$ meV and $\gamma_{\text{exc}} \approx 37.5$ meV, respectively. By fitting the measured PL spectrum of exciton polaritons in Figure 3(c), we obtained the exciton polariton mode energies $E_{\text{LPB,UPB}}(k_x)$, as shown in Figure 2(b). We fitted the data in Figure 2(b) using Equation (1) and determined the exciton-photon coupling strength $g = 17.8$ meV. According to Equation (2), we calculated the Rabi splitting value $2\hbar\Omega = 34.6$ meV. These parameters fully satisfy the strong exciton-photon coupling conditions described in Equations (3) and (4). Therefore, we achieved strong coupling between excitons and cavity photons at room temperature in the monolayer $WS_2$/PC hybrid device.

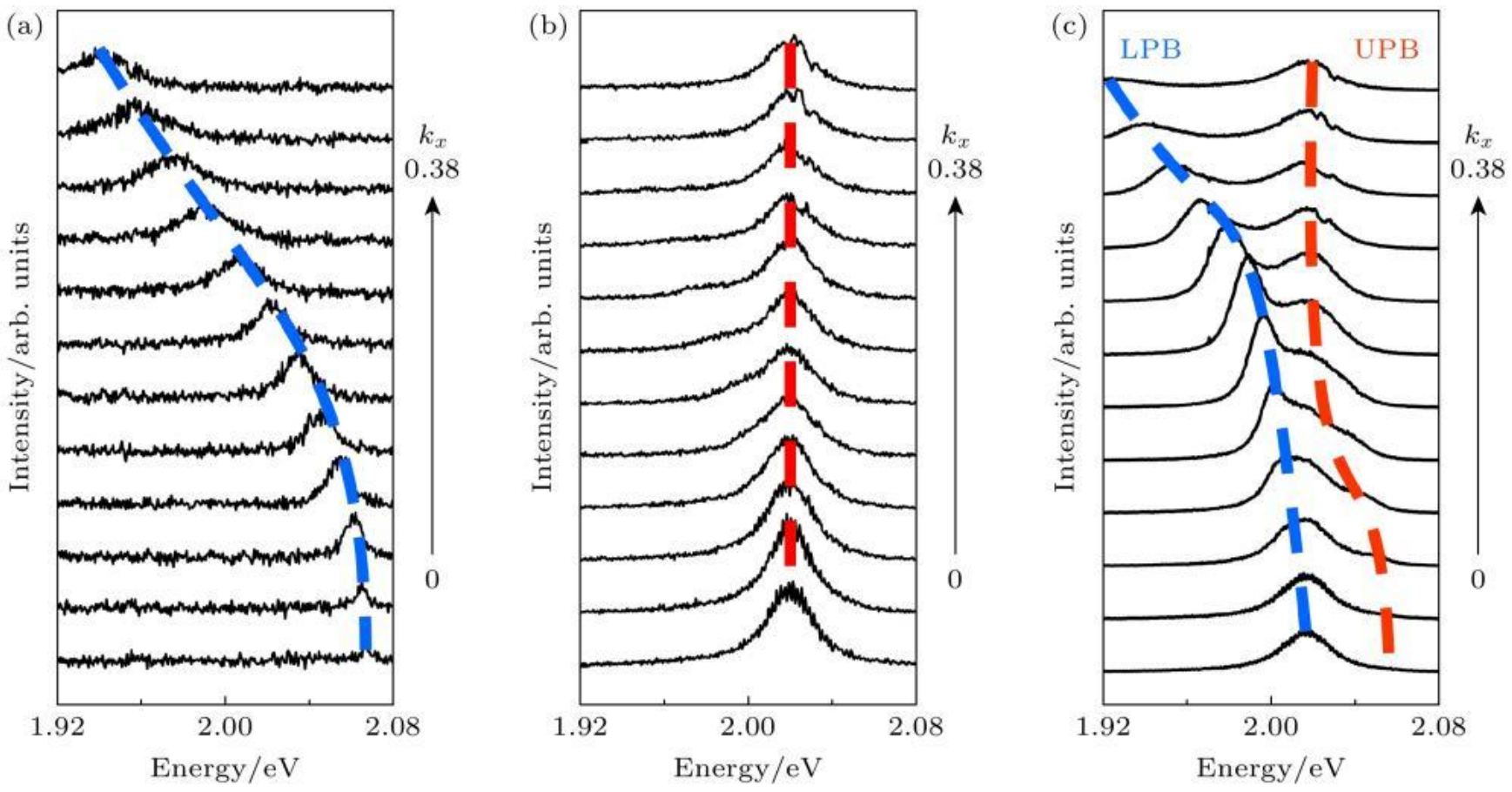

**Fig. 3 Normalized PL spectra of (a) bare PC, (b) 1L $WS_2$, and (c) the $WS_2$/PC device from $k_x = 0$ to $k_x = 0.38$. The data are extracted from the corresponding spectra in Fig. 3, where the blue dashed line represents the LPB and the red dashed line represents the UPB for visual guidance.**

The suspended $SiN_x$ photonic crystal in this work forms an optical microcavity with a high quality factor and an ultrasmall mode volume. The monolayer $WS_2/SiN_x$ hybrid device exhibits a Rabi splitting of approximately 34.6 meV at room temperature. This performance is comparable to results obtained in exciton-polariton systems based on Fabry-Pérot cavities and other photonic crystals[19,21,42-46].

# 4 Conclusion

This work designed and fabricated a suspended photonic crystal structure made of $SiN_x$. We integrated a suspended photonic crystal bound state in the continuum (BIC) microcavity with monolayer $WS_2$ for the first time. This integration successfully produced a monolayer $WS_2/SiN_x$ hybrid device. The device achieved strong coupling with excitons in monolayer $WS_2$ at room temperature, yielding a Rabi splitting of approximately 34.6 meV. This novel design of a photonic crystal microcavity for realizing strong coupling between monolayer transition metal dichalcogenide (TMDC) excitons and cavity photons provides new insights for applying van der Waals materials to exciton-polariton physics and related devices. Furthermore, it lays a significant foundation for the development and application of room-temperature quantum devices.

# Data Availability Statement

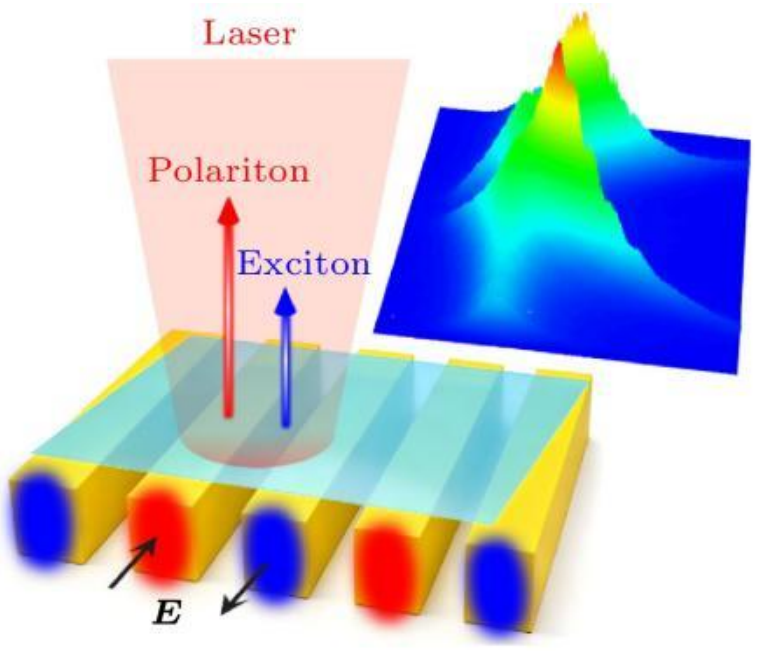

# References

1. Hopfield J J 1958 *Phys. Rev.* **112** 1555
2. Weisbuch C, Nishioka M, Ishikawa A, Arakawa Y 1992 *Phys. Rev. Lett.* **69** 3314
3. Ma S Q, Deng A L, Lv B S, Hu C, Shi Z W 2022 *Acta Phys. Sin.* **71** 127104
4. Duan J H, Chen J N 2019 *Acta Phys. Sin.* **68** 110701
5. Deng H, Haug H, Yamamoto Y 2010 *Rev. Mod. Phys.* **82** 1489
6. Amo A, Lefrère J, Pigeon S, Adrados C, Ciuti C, Carusotto I, Houdré R, Giacobino E, Bramati A 2009 *Nat. Phys.* **5** 805
7. Carusotto I, Ciuti C 2013 *Rev. Mod. Phys.* **85** 299
8. Qian C J, Wu S Y, Song F L, Peng K, Xie X, Yang J N, Xiao S, Steer M J, Thayne I G, Tang C C, Zuo Z C, Jin K J, Gu C Z, Xu X L 2018 *Phys. Rev. Lett.* **120** 213901
9. Kudelin I, Groman W, Ji Q X, Guo J, Kelleher M L, Lee D, Nakamura T, McLemore C A, Shirmohammadi P, Hanifi S, Cheng H T, Jin N J, Wu L, Halladay S, Luo Y Z, Dai Z W, Jin W, Bai J W, Liu Y F, Zhang W, Xiang C, Chang L, Iltchenko V, Miller O, Matsko A, Bowers S M, Rakich P T, Campbell J C, Bowers J E, Vahala K J, Quinlan F, Diddams S A 2024 *Nature* **627** 534

10. Park G C, Park K 2021 *Sci. Rep.* **11** 19575
11. Brekenfeld M, Niemietz D, Christesen J D, Rempe G 2020 *Nat. Phys.* **16** 647
12. Zhou Y X, Li Z P, Chen J N 2024 *Acta Phys. Sin.* **73** 080701
13. Christopoulos S, von Högersthal G B H, Grundy A J D, Lagoudakis P G, Kavokin A V, Baumberg J J, Christmann G, Butté R, Feltin E, Carlin J F, Grandjean N 2007 *Phys. Rev. Lett.* **98** 126405
14. Li F, Orosz L, Kamoun O, Bouchoule S, Brimont C, Disseix P, Guillet T, Lafosse X, Leroux M, Leymarie J, Mexis M, Mihailovic M, Patriarche G, Réveret F, Solnyshkov D, Zuniga-Perez J, Malpuech G 2013 *Phys. Rev. Lett.* **110** 196406
15. Kéna-Cohen S, Davanço M, Forrest S R 2008 *Phys. Rev. Lett.* **101** 116401
16. Chen F, Zhou H, Li H, Cao J H, Luo S, Sun Z, Zhang Z, Shao Z Q, Sun F H, Zhou B E, Dong H X, Xu H L, Xu H X, Kavokin A, Chen Z H, Wu J 2022 *Nano Lett.* **22** 2023
17. Song B S, Noda S, Asano T, Akahane Y 2005 *Nat. Mater.* **4** 207
18. Kosaka H, Kawashima T, Tomita A, Notomi M, Tamamura T, Sato T, Kawakami S 1998 *Phys. Rev. B* **58** R10096
19. Zhang L, Gogna R, Burg W, Tutuc E, Deng H 2018 *Nat. Commun.* **9** 713
20. Maggiolini E, Polimeno L, Todisco F, Di Renzo A, Han B, De Giorgi M, Ardizzone V, Schneider C, Mastria R, Cannavale A, Pugliese M, De Marco L, Rizzo A, Maiorano V, Gigli G, Gerace D, Sanvitto D, Ballarini D 2023 *Nat. Mater.* **22** 964
21. Liu W J, Ji Z R, Wang Y H, Modi G, Hwang M, Zheng B Y, Sorger V J, Pan A L, Agarwal R 2020 *Science* **370** 600
22. Ardizzone V, Riminucci F, Zanotti S, Gianfrate A, Efthymiou-Tsironi M, Suàrez-Forero D G, Todisco F, De Giorgi M, Trypogeorgos D, Gigli G, Baldwin K, Pfeiffer L, Ballarini D, Nguyen H S, Gerace D, Sanvitto D 2022 *Nature* **605** 447
23. Riminucci F, Ardizzone V, Francaviglia L, Lorenzon M, Stavrakas C, Dhuey S, Schwartzberg A, Zanotti S, Gerace D, Baldwin K, Pfeiffer L N, Gigli G, Ogletree D F, Weber-Bargioni A, Cabrini S, Sanvitto D 2022 *Phys. Rev. Appl* **18** 024039
24. Kasprzak J, Richard M, Kundermann S, Baas A, Jeambrun P, Keeling J M J, Marchetti F M, Szymańska M H, André R, Staehli J L, Savona V, Littlewood P B, Deveaud B, Dang L S 2006 *Nature* **443** 409
25. Zhu T Y, Chen Z L, Wang X Y, Huang Z M, Zhao H B, Wang J 2025 *Chin. Phys. B* **34** 94202
26. Xie W, Dong H X, Zhang S F, Sun L X, Zhou W H, Ling Y J, Lu J, Shen X C, Chen Z H 2012 *Phys. Rev. Lett.* **108** 166401
27. Kéna-Cohen S, Forrest S R 2010 *Nat. Photonics* **4** 371
28. Su R, Diederichs C, Wang J, Liew T C H, Zhao J X, Liu S, Xu W G, Chen Z H, Xiong Q H 2017 *Nano Lett.* **17** 3982
29. Zhao J X, Su R, Fieramosca A, Zhao W J, Du W, Liu X, Diederichs C, Sanvitto D, Liew T C H, Xiong Q H 2021 *Nano Lett.* **21** 3331
30. Mak K F, Lee C G, Hone J, Shan J, Heinz T F 2010 *Phys. Rev. Lett.* **105** 136805
31. Ugeda M M, Bradley A J, Shi S F, da Jornada F H, Zhang Y, Qiu D Y, Ruan W, Mo

S K, Hussain Z, Shen Z X, Wang F, Louie S G, Crommie M F 2014 *Nat. Mater.* **13** 1091

32. Wang S, Ukhtary M S, Saito R 2020 *Physical Review Research* **2** 033340
33. Zhu B R, Chen X, Cui X D 2015 *Sci. Rep.* **5** 9218
34. He K L, Kumar N, Zhao L, Wang Z F, Mak K F, Zhao H, Shan J 2014 *Phys. Rev. Lett.* **113** 026803
35. Lan W, Fu P, Ji C, Wang G, Yao Y, Gu C, Liu B 2023 *Appl. Phys. Lett.* **122** 151102
36. Mak K F, Shan J 2016 *Nat. Photonics* **10** 216
37. Akahane Y, Asano T, Song B S, Noda S 2003 *Nature* **425** 944
38. Al-Ani I A M, As’Ham K, Huang L, Miroshnichenko A E, Lei W, Hattori H T 2022 *Adv. Opt. Mater.* **10** 2101120
39. Kassa-Baghdouche L, Boumaza T, Cassan E, Bouchemat M 2015 *Optik* **126** 3467
40. Castellanos-Gomez A, Buscema M, Molenaar R, Singh V, Janssen L, van der Zant H S J, Steele G A 2014 *2D Mater.* **1** 011002
41. Li Q Y, Alfrey A, Hu J Q, Lydick N, Paik E, Liu B, Sun H P, Lu Y, Wang R Y, Forrest S, Deng H 2023 *Nat. Commun.* **14** 1837
42. Barachati F, Fieramosca A, Hafezian S, Gu J, Chakraborty B, Ballarini D, Martinu L, Menon V, Sanvitto D, Kéna-Cohen S 2018 *Nat. Nanotechnol.* **13** 906
43. Dufferwiel S, Schwarz S, Withers F, Trichet A A P, Li F, Sich M, Del Pozo-Zamudio O, Clark C, Nalitov A, Solnyshkov D D, Malpuech G, Novoselov K S, Smith J M, Skolnick M S, Krizhanovskii D N, Tartakovskii A I 2015 *Nat. Commun.* **6** 8579
44. Zhang L, Wu F C, Hou S C, Zhang Z, Chou Y H, Watanabe K J, Taniguchi T, Forrest S R, Deng H 2021 *Nature* **591** 61
45. Kravtsov V, Khestanova E, Benimetskiy F A, et al. 2020 *Light: Sci. Appl.* **9** 56
46. Yang C, Huang L, Li Y, Zhai X, Ai Q, Xing C, Yang X, Gu Y, Li P, Li Z, Dai H, Feng L, Liu L, Wang X, Gao T 2025 *Chin. Phys. B* **34** 09783